\documentclass[twocolumn,prd, aps, notitlepage, nofootinbib, showpacs, superscriptaddress,longbibliography]{revtex4-1}
\usepackage{amssymb,amsmath,amsfonts,graphicx,epsf,soul}
\usepackage{aas_macros}
\usepackage{lipsum}
\usepackage[dvipsnames]{xcolor}
\usepackage{bm}
\usepackage{listings}
\definecolor{codegreen}{rgb}{0,0.6,0}
\definecolor{codegray}{rgb}{0.5,0.5,0.5}
\definecolor{codepurple}{rgb}{0.58,0,0.82}
\definecolor{backcolour}{rgb}{0.95,0.95,0.92}
\usepackage{mathrsfs}
\usepackage[scr=boondox,  
            cal=esstix]   
           {mathalpha}
\usepackage{MnSymbol}
\usepackage{ulem}
           
\newcommand{\aEMRI}{\ensuremath{a_{\bullet}}}

\newcommand{\mEMRI}{\ensuremath{m_{\bullet}}}
\newcommand{\pdisk}{\ensuremath{\mathfrak{p}}}
\newcommand{\qdisk}{\ensuremath{\mathfrak{q}}}
\newcommand{\OmegaEMRI}{\ensuremath{\Omega_{\bullet}}}
\newcommand{\epssoft}{\ensuremath{\epsilon_{\mathrm{soft}}}}
\newcommand{\bsoft}{\ensuremath{b}}
\newcommand{\dotEdisk}{\dot{E}_{\mathrm{disk}}}

\makeatletter
\newcommand{\oset}[3][0ex]{%
  \mathrel{\mathop{#3}\limits^{
    \vbox to#1{\kern-2\ex@
    \hbox{$\scriptstyle#2$}\vss}}}}
\makeatother

\graphicspath{{./}{Figures/}}

\usepackage{hyperref}%
\hypersetup{
  colorlinks=true,       %
  linkcolor=MidnightBlue,%
  citecolor=MidnightBlue,%
  urlcolor=MidnightBlue  %
}

\defcitealias{Dittmann:2026rtj}{I}

\allowdisplaybreaks[4]
\begin{document}

\title{Eccentric Extreme-Mass-Ratio-Inspirals in Gaseous Disks}
\author{Abhishek Hegade K. R.}
\altaffiliation{The first and second authors contributed equally.}
\affiliation{Leinweber Forum For Theoretical Physics, Princeton University, Princeton, NJ 08544, USA}

\author{Alexander J. Dittmann}
\altaffiliation{NASA Hubble Fellowship Program, Einstein Fellow}
\affiliation{Institute for Advanced Study, 1 Einstein Drive, Princeton, NJ 08540, USA}

\author{Callum W. Fairbairn}
\affiliation{Institute of Astronomy, University of Cambridge, Madingley Rd, Cambridge CB3 0HA, UK}

\begin{abstract} 
Many formation channels predict eccentric extreme mass-ratio inspirals (EMRIs). We study, for the first time, relativistic, eccentric disk-EMRI interactions. For supersonic EMRIs, when the EMRI eccentricity exceeds the disk aspect ratio, the inspiral is usually \textit {slower} than predicted by gravitational wave emission. 
Hence, small eccentricities in the late inspiral might leave accretion disk-dependent signatures in the gravitational waveform observed by space-based gravitational wave detectors, opening a path to measuring these properties of the inner regions of AGN accretion disks.
\end{abstract}
\maketitle
Extreme mass-ratio inspirals are among the primary expected sources for space-based gravitational-wave (GW) detectors such as the Laser Interferometer Space Antenna (LISA)~\cite{LISA:2022yao,Luo_2016}.
While current ground-based GW detectors primarily observe the final stages of stellar-mass compact binary inspirals and mergers, EMRIs will execute hundreds of thousands of orbital cycles during a few-year observational window.
This makes them excellent probes of the spacetime geometry of the supermassive black holes (SMBHs) as their gravitational waveforms may accumulate measurable deviations from the predictions of vacuum general relativity, arising from astrophysical environments~\cite{Kocsis_2011,Yunes:2011ws,Silva:2022blb,Yin_2025,Silva:2025lkl,Lui:2026uai,Seymour:2026txk}, exotic matter distributions~\cite{Speeney:2022ryg,Vicente:2025gsg,dyson2025environmentaleffectsextrememass,Li:2025ffh,Xu:2026cky,Xu:2026aic}, or potential modifications to general relativity in the strong-field regime~\cite{Yang:2026erj,Zi:2026zpw,Gliorio:2026yvh}.

In active galactic nuclei (AGN), the most well-motivated astrophysical source of non-vacuum effects is the interaction between the gaseous accretion disks surrounding SMBHs and the EMRI. Gaseous accretion disks can enhance EMRI formation rates~\cite{2007MNRAS.374..515L,Pan_2021,Zeng:2026ydj} by capturing stellar-mass black holes, dissipating their orbital energy and angular momentum, and potentially forming stars and black holes in situ through gravitational instability.
Once embedded in the disk, an EMRI exchanges energy and angular momentum with the surrounding gas, which modifies its orbital evolution and the resulting GW signal.
Modeling these interactions is therefore essential for understanding EMRI formation channels, assessing the potential of LISA to constrain accretion disk physics~\cite{Yunes:2011ws,Kocsis_2011,Speri_2023}, and avoiding systematic biases in tests of general relativity~\cite{Barausse:2014tra,Copparoni:2025vty,Kejriwal:2025jao}.

Disk-EMRI interactions around SMBHs are the relativistic counterparts of the disk-satellite interactions in galactic dynamics and planetary physics~\cite{1979ApJ...233..857G,GT-disc-satellite-interaction,Ward-1986,1993ApJ...419..155A,Ward-1997,2002ApJ...565.1257T,K&P_1993,Miranda_2019}.
Recently, several studies have extended Newtonian results from disk-satellite theory to the relativistic regime in order to model disk-EMRI interactions around SMBHs~\cite{Hirata_2011,Hirata_2011_II,HegadeKR:2025rpr,HegadeKR:2025dur,Duque:2025yfm,Dyson:2026ddd,Dittmann:2026rtj}.
Analytical~\cite{HegadeKR:2025rpr,HegadeKR:2025dur,Duque:2025yfm} and semi-analytical~\cite{Dyson:2026ddd,Dittmann:2026rtj} calculations have demonstrated that relativistic effects can substantially modify disk-EMRI interactions in the inner regions of accretion disks.
In particular, the strong gravitational field and spin of the SMBH modify the structure of the spiral density waves excited in the disk, leading to significant changes in the torque and energy exchanged between the disk and the EMRI compared with Newtonian theory.

\begin{figure*} 
    \centering
    \includegraphics[width=1.0\linewidth]{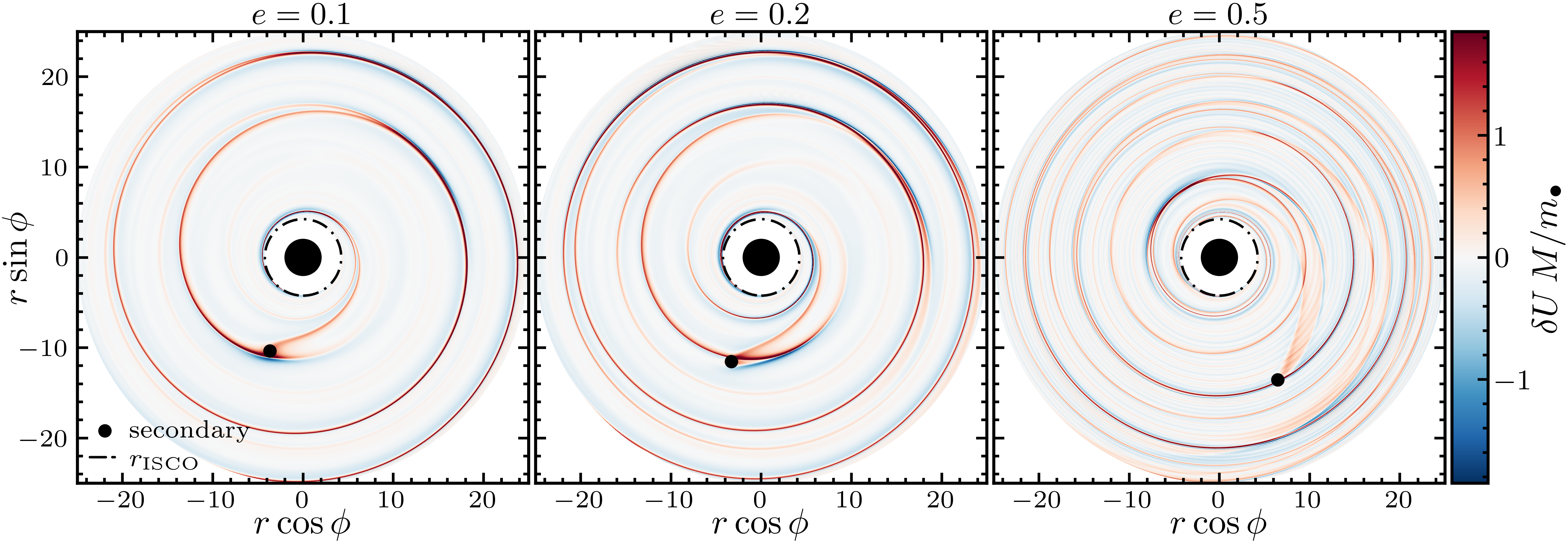}
    \caption{Spiral density waves raised in the disk due to the motion of the secondary visualized through the fluid enthalpy $\delta U$ for $(\pdisk, \qdisk, h_0, \chi, \aEMRI) = (2,1,0.1,0.5,10M)$. The figure shows the morphology of the waves when the secondary is at the apocenter. The increase in eccentricity (compare left, center and right columns) leads to stronger winding of the spiral structure and the appearance of finer substructures that impact the torque and power.
    }
    \label{fig:spiral_waves_grid}
\end{figure*}

However, these relativistic calculations have so far focused on EMRIs moving on circular orbits.
In reality, several EMRI formation channels~\cite{Mancieri_2026} predict substantial orbital eccentricities, making it important to understand how eccentric motion modifies the interaction with the surrounding disk.
In this work, we present the \textit{first relativistic analysis} of eccentric EMRI-disk interactions.
Using the theory of relativistic disk-EMRI interactions developed in~\cite{Dittmann:2026rtj} (Paper~\citetalias{Dittmann:2026rtj} henceforth), we quantify the impact of eccentricity on relativistic disk-EMRI interactions. 
We examine how eccentricity modifies the morphology of the spiral-density waves, focusing on the transition from subsonic radial motion at low eccentricities to supersonic radial orbital motion at high eccentricities~\cite{Fairbairn_2022,Fairbairn_Rafikov_2025}.
We calculate the torque and power exchanged between the disk and the EMRI, and determine their dependence on orbital eccentricity, the SMBH spin, and the disk aspect ratio.

We find that eccentricity can change the direction of energy transfer between the EMRI and the disk~\cite{Fairbairn_2022,Fairbairn_Rafikov_2025}.
Depending on the radial surface-density profile, disk interactions can either enhance orbital energy loss and accelerate the inspiral or transfer energy to the EMRI and slow its inspiral~\cite{fairbairn2025pushing}. 
Crucially, disk-EMRI interactions typically \textit{add} energy to the EMRI orbit when the EMRI eccentricity exceeds roughly twice the disk aspect ratio, making GWs potentially sensitive probes not only of the surface density and its gradients but also of its thickness.
We also compare the disk-induced power with GW emission, demonstrating that disk interactions can significantly alter the orbital evolution at sufficiently large orbital separations.
Our results provide a framework for understanding the influence of gaseous environments on EMRIs, identifying accretion-disk-induced imprints on LISA gravitational-wave signals and modeling EMRI populations.
\vspace{0.15cm}

\noindent
\textit{Notation}. We use geometric units $c=1=G$ throughout and the metric signature is $(-,+,+,+)$.
The mass and spin of the SMBH are denoted by $M$ and $\chi$; the mass of secondary is denoted by $m_{\bullet}$. 
\vspace{0.15cm}

\noindent
\textbf{\textit{Mathematical Formalism.}}
In this paper, we will analyze the interaction between the secondary and an accretion disk with height-integrated energy density $\varepsilon$, pressure $p$ and sound speed $c_s$.
The fluid profiles are parameterized by simple power laws
\begin{align}
    \varepsilon = \varepsilon_0 \left( \frac{r}{\aEMRI} \right)^{-\pdisk} , 
    p = c_s^2 \varepsilon \,, 
    c_s = h_0\, \aEMRI\, \OmegaEMRI\, \left( \frac{r}{\aEMRI} \right)^{-\qdisk/2}
    \,,
\end{align}
where $\varepsilon_0$ is a fiducial energy density, $h_0 a_{\bullet}$ is a fiducial scale height, $(\pdisk,\qdisk)$ are free constants that set the surface density and sound speed slopes, $\aEMRI$ is the semi-major axis of the EMRI and $\OmegaEMRI(\aEMRI)$ is the orbital frequency of a fiducial observer on a circular orbit evaluated at the semi-major axis of the secondary.

We model the secondary as an eccentric equatorial geodesic in Kerr spacetime, characterized by radial and azimuthal frequencies $\Omega_r$ and $\Omega_\phi$. 
The gravitational perturbation sourced by the secondary is approximated using its leading-order singular field~\cite{Poisson_2011} and decomposed into Fourier harmonics with frequencies $\omega_{m\ell}=m(\Omega_\phi-\Omega_r)+\ell\Omega_r$. 
For each harmonic, we solve the linearized fluid equations as a radial boundary-value problem with outgoing-wave boundary conditions, using a fourth-order implicit numerical scheme. 

The motion of the secondary in the accretion disk creates non-axisymmetric spiral density waves whose evolution is governed by a Lagrangian; see Sec. II of Paper~\citetalias{Dittmann:2026rtj}.
The Lagrangian framework allows us to extract the energy density and the angular momentum density in the spiral waves from Noether's theorem.
We use $F_J$, $\mathfrak{T}$, $F_E$ and $\mathscr{P}$ to denote advected angular momentum flux, the radially integrated torque, advected energy flux and the power imparted onto the disk due to the EMRI. 
The characteristic values for the torque and power are denoted as $F_{J,0}$ and $F_{J,0} \OmegaEMRI$ where
\begin{align}\label{eq:characteristic-flux-values}
    F_{J,0} \equiv \frac{\varepsilon_0 \aEMRI^4 \OmegaEMRI(\aEMRI)^2}{h_0^3} q^2
    \,,
\end{align}
and $q$ is the mass ratio. The details of the torque calculation are provided in Paper~\citetalias{Dittmann:2026rtj} and the supplementary material. 
\vspace{0.15cm}

\noindent\textbf{\textit{Spiral structure.}}
Eccentric EMRIs move radially through the accretion disk, with a characteristic velocity $v_r \sim e\aEMRI\Omega_r$.
Comparing this with the local sound speed $c_s \sim h_0\aEMRI\OmegaEMRI$, we obtain the characteristic radial Mach number
\begin{align}
    \mathcal{M}_r \equiv \frac{v_r}{c_s}
    \sim \frac{e}{h_0}\frac{\Omega_r}{\OmegaEMRI}
    \sim \frac{e}{h_0}\,.
\end{align}
As we illustrate now, the interaction changes qualitatively as the radial motion of the secondary transitions from subsonic ($e<h_0$) to transonic ($e\sim h_0$) and supersonic ($e>h_0$) regimes.

\begin{figure}[h!]
    \centering
    \includegraphics[width=0.98\linewidth]{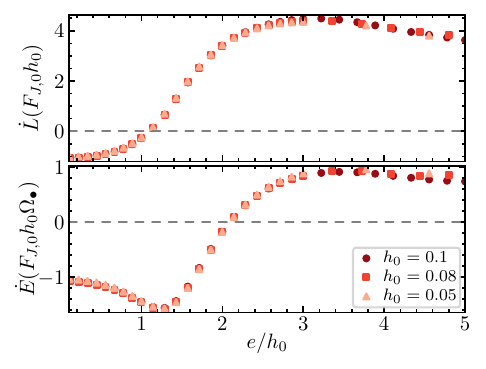}
    \caption{
    Universality of the torque and power transition across different disk thicknesses for $\pdisk=\qdisk=\chi=0$ and $a_{\bullet}=20M$.
    The torque and power transition rapidly to positive values around $e\sim 2h_0$, regardless of the disk aspect ratio.
    }
    \label{fig:torque_vs_h0}
\end{figure}

In Fig.~\ref{fig:spiral_waves_grid}, we study the excitation of spiral density waves in an accretion disk with aspect ratio $h_0=0.1$ near a rotating SMBH ($\chi=0.5$).
The secondary moves with a fixed semi-major axis $a_{\bullet}=10M$, and we increase the eccentricity from subsonic ($e=0.1$) to supersonic values ($e=0.5$) across the different panels.
The spiral waves excited by subsonic radial motion (left panel) have large-scale, spatially coherent spiral arms and look visually similar to the spiral density waves raised in the case of a circular orbit; compare the left panel with Fig.~1 of Paper~\citetalias{Dittmann:2026rtj}. This transition from subsonic to supersonic radial motion means that the orbital evolution of a disk-embedded EMRI is more sensitive to the ratio $e/h_0$ than to either individually, and we illustrate this quasi-universality quantitatively in Fig.~\ref{fig:torque_vs_h0}.

As we move into the transonic (middle panel) and supersonic (right panel) regimes, the spiral patterns within the disk become increasingly complex, with a proliferation of less-pronounced spiral arms having much sharper pitch angles than those excited in the subsonic case.
The spiral waves also intersect one another, and small-scale dynamical structures arise because the forcing of the disk is spread over multiple temporal harmonics and excites widely distributed resonances throughout the disk.
If not overwhelmed by turbulence, and at high enough amplitude, such spirals could produce electromagnetic counterparts to disk-embedded EMRIs, for example, through their periodic imprints on X-ray reflection spectra~\cite{2014MNRAS.441..900M}.
\begin{figure}[h!]
    \centering
    \includegraphics[width=0.98\linewidth]{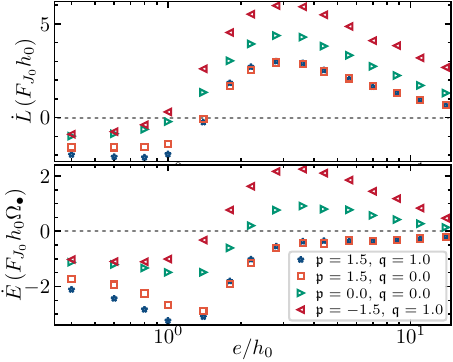}
    \caption{The torque and power on EMRIs of various eccentricities for various background gradients for $a_\bullet = 30M$, $\chi=0$, $h_0=0.05$. Once $e\gtrsim h_0$ the torque, and power for shallower disk profiles becomes positive, though the details depend on the background slopes. 
    These disk torques always act to circularize eccentric EMRIs, even when injecting energy into the EMRI orbit.}
    \label{fig:pq_survey}
\end{figure}
\vspace{0.15cm}

\noindent
\noindent\textbf{\textit{Energy and angular momentum transfer.}}
The EMRI exchanges energy and angular momentum with the disk at Lindblad resonances, which launch spiral density waves propagating radially at roughly the local sound speed, and at corotation resonances, whose evanescent response deposits angular momentum locally.
EMRIs on quasi-circular orbits nearly always have their energy extracted by these torques, causing them to inspiral more rapidly.
On the other hand, eccentric EMRIs can extract energy from disks, slowing their inspirals or potentially migrating outwards~\cite{Fairbairn_2022}.

\begin{figure}[h!]
    \centering
    \includegraphics[width=1.0\linewidth]{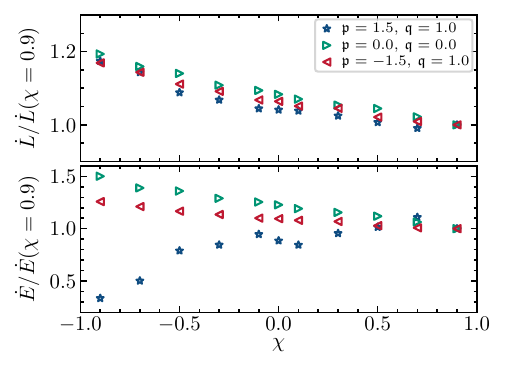}
    \caption{
    Dependence of the torque and power on the spin of the SMBH for a radially supersonic EMRI ($e=0.2, h_0=0.05, a_{\bullet} = 15 M$) for different accretion disk profiles.
    The accretion disk surface density gradient influences the motion of the spiral waves near the SMBH and the proximity of the ISCO to the pericenter sets the spin dependence. 
    }
    \label{fig:torque_and_power_vs_SMBH_spin}
\end{figure}

In Fig.~\ref{fig:pq_survey}, we survey the disk-induced torque and power on relativistic eccentric EMRIs around Schwarzschild black holes for different radial disk profiles characteristic of various regions across AGN disk models \cite{1973A&A....24..337S,Novikov-Thorne}.
At small eccentricities ($e<0.1$), the accretion disk extracts energy and angular momentum from the EMRI.
As eccentricity increases, the torque undergoes a rapid transition from negative to positive values around $e\sim 0.1$, accompanied by positive power imparted onto the EMRI unless the surface energy density decreases steeply ($\pdisk=1.5$). This positive power for low values of $\pdisk$ has previously been discussed in the planet-disk literature \cite{PapaloizouLarwood_2000, FendykeNelson_2014,fairbairn2025pushing}. When the perturber's eccentricity exceeds $h_0$, its radial motion first becomes transonic, allowing it to chase and even intersect its own spiral wake (see the middle and right panels of Fig.~\ref{fig:spiral_waves_grid}), facilitating an enhanced interaction. 
When $e = 2 h_0$, the Mach number at apocenter also becomes transonic. The background gas moves azimuthally faster than the EMRI, so the trailing wake azimuthally leads the perturber and pulls positively on it. Since the time spent near apocenter is longer than pericenter, this dominates the interaction and promotes outwards migration, provided the energy density does not drop off too steeply between apsides. The precise eccentricity at which the direction of disk-induced migration changes, however, depends on the background fluid profiles; see Fig.~\ref{fig:compare_to_GW} below.

The results from Figs.~\ref{fig:spiral_waves_grid} and~\ref{fig:pq_survey} suggest that the torque and power change rapidly when $e\sim h_0$.
To test the dependence of this transition on the disk thickness, in Fig.~\ref{fig:torque_vs_h0} we survey the torque and power for different disk aspect ratios.
We find that both quantities change sign approximately when $1<e/h_0 < 2$, regardless of the disk thickness, demonstrating that the transition occurs at a characteristic radial Mach number of order unity.
This universality suggests that even small eccentricities can significantly modify disk-EMRI interactions in geometrically thin disks, potentially leaving distinctive signatures in the orbital evolution of EMRIs.
Moreover, the scaling with $e/h_0$ could provide a useful basis for developing surrogate models of disk-induced orbital evolution, both for protoplanetary disks and relativistic disk-EMRI interactions.

So far, we have focused primarily on the influence of eccentricity and disk thickness on the disk-EMRI interaction.
However, in the inner regions of accretion disks, relativistic effects can also significantly modify the energy and angular momentum exchange.
As demonstrated in Paper~\citetalias{Dittmann:2026rtj}, the SMBH spin can strongly influence disk-EMRI interactions through its effect on the location of the innermost stable circular orbit (ISCO).
The presence of the ISCO removes certain inner Lindblad resonances, and strong precession as we approach the ISCO increases the strength of the inner Lindblad resonances relative to the outer Lindblad resonances~\cite{HegadeKR:2025dur,HegadeKR:2025rpr}.
To investigate the impact of spin on eccentric orbits, we survey the torque and power in Fig.~\ref{fig:torque_and_power_vs_SMBH_spin} for different SMBH spins and accretion disk profiles.
We fix the semi-major axis at $a_{\bullet}=15M$ and consider an eccentric orbit with $e=0.2$ in a disk with aspect ratio $h_0=0.05$.
For large prograde spins, the ISCO is very far from the pericenter and the torque and power show small variations.
As the spin decreases, the ISCO moves closer to the pericenter of the EMRI, and we see that the torque can change significantly for highly retrograde spins. 
The sensitivity of the torque and power also varies across accretion disk profiles due to differences in how spiral waves propagate close to the ISCO.
\vspace{0.15cm}

\noindent
\textbf{\textit{Comparison to gravitational wave emission.}}
EMRIs in the LISA band will undergo thousands of orbital cycles before the secondary eventually plunges into the SMBH. 
In vacuum general relativity, the orbital evolution is driven by gravitational-wave emission, whose leading-order energy flux is given by
\begin{align}\label{eq:GW-emission}
    \dot{E}_{\mathrm{GW}}
    \sim 
    -\frac{32}{5}q^2
    \left(\frac{M}{\aEMRI}\right)^5
    \,.
\end{align}
Disk-EMRI interactions provide an additional channel for energy and angular-momentum exchange, leading to deviations from the orbital evolution predicted in vacuum general relativity.
To quantify the relative importance of these effects, we consider an accretion disk with a constant aspect ratio ($\qdisk=1$) of $h_0=0.05$, surrounding a SMBH of mass $M=10^6M_\odot$ and dimensionless spin $\chi=0.9$. We parameterize the surface density of the disk in physical units as
\begin{align}\label{eq:surface-energy-density}
    \varepsilon(r)
    =10^4\left(\frac{r}{10M}\right)^{-\pdisk}
    \quad \mathrm{g\,cm^{-2}}
    \,.
\end{align}
In the top panel of Fig.~\ref{fig:compare_to_GW}, we compare the disk-induced orbital power on the EMRI (denoted in this section by $\dotEdisk$),
with the gravitational-wave energy loss computed from black-hole perturbation theory toolkit~\cite{BHPToolkit} for $\pdisk=1.5$ (circles and solid lines) and $\pdisk=-1.5$ (squares and dashed lines). 
At large orbital separations ($\aEMRI\gtrsim100M$), disk-EMRI interactions dominate over gravitational-wave emission and significantly influence the orbital evolution. 
From Eqs.~\eqref{eq:characteristic-flux-values} and \eqref{eq:GW-emission}, the relative scaling of the two contributions is approximately
\begin{align}
    \left|\frac{\dotEdisk}
    {\dot{E}_{\mathrm{GW}}}
    \right|
    \sim
    \left(\frac{\aEMRI}{M}\right)^{9/2-\pdisk}
    \,,
\end{align}
Hence, at fixed eccentricity, the relative importance of disk-induced power increases more steeply with orbital separation for $\pdisk=-1.5$ than for $\pdisk=1.5$.

\begin{figure}[h!]
    \centering
    \includegraphics[width=\linewidth]{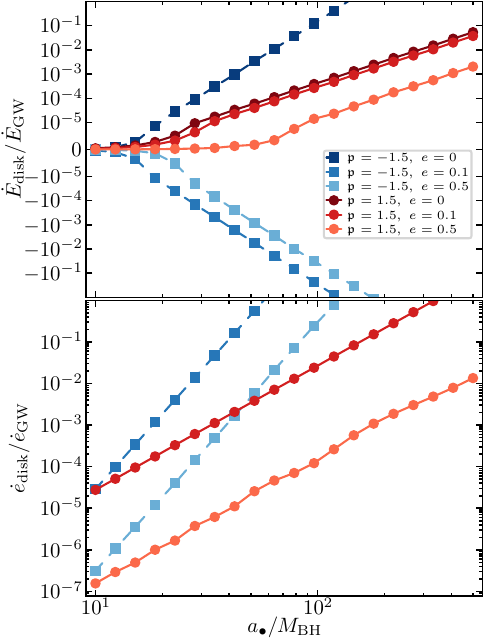}
    \caption{Comparison of disk-induced power on the secondary to gravitational wave energy loss (top) and eccentricity (bottom) as a function of the semi-major axis for different values of eccentricity and surface energy density gradient [Eq.~\eqref{eq:surface-energy-density}] for a constant aspect ratio disk $h_0 = 0.05$. Observe that transonic $(e = 0.1)$ and supersonic motion $(e=0.5)$ in a disk with $\pdisk=-1.5$ slow down the inspiral due to positive power in disk-EMRI interactions.
    The eccentricity damping rate overtakes the gravitational-wave contribution at smaller radii compared to the energy evolution. 
    }
    \label{fig:compare_to_GW}
\end{figure}

As discussed above, both the magnitude and sign of disk-induced energy exchange depend sensitively on whether the relative motion between the secondary and the disk is transonic or supersonic. For $\pdisk=-1.5$ (squares), both the transonic ($e=0.1$) and supersonic ($e=0.5$) configurations exhibit positive disk-induced power. In this regime, disk-EMRI interactions slow the inspiral. On the other hand, for $\pdisk = 1.5$, all values of $e$ lead to a faster inspiral compared to vacuum general relativity.

Although Fig.~\ref{fig:compare_to_GW} displays results only for $\pdisk=\pm 1.5$, our broader parameter survey from Fig.~\ref{fig:pq_survey} indicates that positive disk-induced orbital power occurs over a substantial range of surface-density gradients. Since the radial Mach number is controlled by the ratio $e/h_0$ [Fig.~\ref{fig:torque_vs_h0}], the trans/supersonic regime relevant to this behavior should also be easily accessible in the inner regions of geometrically thinner disks ($h_0 \sim 10^{-3}$--$10^{-2}$) surrounding SMBHs for very small values of eccentricities.
Hence, measuring a slower inspiral than in vacuum general relativity could provide strong evidence for transonic or supersonic motion in accretion disks; measuring an EMRI transitioning from slower- to faster-than-vacuum inspiral would then constrain the disk aspect ratio. 

Furthermore, results from the bottom panel of Fig.~\ref{fig:compare_to_GW} show that disk-induced eccentricity damping is much stronger than the gravitational wave contribution for orbits closer to the SMBH.
Because the disk-induced eccentricity damping rate is sensitive to the disk's background gradients, measuring beyond-vacuum orbital evolution contributions could not only indicate the presence of an accretion disk, but also characterize its properties. 

\vspace{0.15cm}

\noindent
\textbf{\textit{Discussion.}}
Modeling the interaction between an accretion disk and an EMRI is important for understanding EMRI formation scenarios and constraining accretion disk physics with gravitational waves.
In this work, we have extended our theory of relativistic disk-EMRI interactions from Paper~\citetalias{Dittmann:2026rtj} to eccentric orbits.
We also developed a fourth-order, adaptive, and implicit numerical scheme to capture the excitation of spiral density waves and the subsequent energy and angular momentum exchange with the EMRI in thin disks. 

Unlike a circular orbit, an eccentric EMRI moves radially relative to the accretion disk.
This radial motion changes the morphology and the nature of energy and angular momentum exchange.
At low radial Mach numbers, the spiral density waves are coherent and retain a dynamical structure similar to that of circular orbits.
As the radial Mach number increases and the EMRI moves into transonic and supersonic regimes, multiple spiral arms are excited and spiral waves can cross each other.
This leads to a rapid change in torque and power imparted onto the EMRI orbit.
For the disk parameters surveyed here, eccentric motion in the transonic and supersonic regime pumps energy into the EMRI orbit rather than draining it.
Hence, in the LISA band, for thin accretion disks, even small eccentricities could slow down the gravitational wave inspiral.
 
Overall, our relativistic framework will help in developing accurate models for disk-driven torques for EMRI population synthesis, gravitational waveform generation and EMRI data analysis~\cite{Duque:2024mfw,Fantoccoli:2026idl}.
The formalism and numerical technique developed here can be naturally extended to study the impact of realistic accretion profiles on EMRI dynamics, incorporate a more accurate description of the EMRI gravitational potential, and study the effects of secondary spin~\cite{Lui:2026uai}.
The linear theory developed here lacks stochastic torques due to turbulence which could be important in magnetized accretion disks. 
Adding these corrections phenomenologically and benchmarking them against nonlinear simulations is another direction for future work.
\vspace{0.15cm}

\noindent
\textbf{\textit{Acknowledgments.}}
The authors are pleased to acknowledge that the work reported on in this paper was substantially performed using Princeton University’s Research Computing resources.
Support for this work was provided by NASA through the NASA Hubble Fellowship grant No. HST-HF2-51553.001, awarded by the Space Telescope Science Institute, which is operated by the Association of Universities for Research in Astronomy, Inc., for NASA, under contract NAS5-26555.
The authors used Codex (OpenAI) to assist with code development, writing and figure preparation. All AI-assisted outputs
have been independently verified by the authors.
\bibliography{ref}
\clearpage
\section*{SUPPLEMENTARY MATERIAL}
\section{Summary of perturbation theory} 
In this section, we summarize linear perturbation theory of disk-EMRI interactions for eccentric orbits. 
We first describe eccentric orbital motion in the equatorial plane in Sec.~\ref{sec:eccentric-orbits}.
Next, we discuss our prescription for the gravitational potential of the EMRI in Sec.~\ref{sec:EMRI-potential}.
Finally, we end this section with a summary of the torque and power diagnostics calculation in Sec.~\ref{sec:torque-power-diag}.
Detailed derivations of the mathematical theory discussed below can be found in Sec. II of Paper~\citetalias{Dittmann:2026rtj}.
\subsection{Eccentric orbits}\label{sec:eccentric-orbits}
In this paper, we are interested in orbits in the equatorial plane. Therefore, we start with a stationary, axisymmetric metric valid close to the equatorial plane $z = 0$~\cite{Page-Thorne-1974}
\begin{align}
    ds^2
    =
    - e^{2\nu} dt^2
    + e^{2\psi}
    \left(d\phi-\tilde{\omega}dt\right)^2
    + e^{2\mu} dr^2
    + dz^2 ,
    \label{eq:pt-metric-form}
\end{align}
where the metric functions depend only on $r$ in the equatorial plane. 
In Kerr spacetime, the metric functions are
\begin{subequations}
\begin{align}
    &\Tilde{\omega} = 
    \frac{2 M^2 \chi }{2 M^3 \chi ^2+2 M r^2+r \Delta (r)}
    \,,\\
    &\exp\left(2\nu\right) = 
    1 - \frac{2M}{r} + \frac{2 \chi M^2}{r} \Tilde{\omega}
    \,,\\    
    &\exp(2\Psi) = 
    \frac{2 M^3 \chi ^2}{r}+2 M r+\Delta (r)
    \,,\\
    &\exp(2\mu) = \frac{r^2}{\Delta(r)}\,,\\
    &\Delta = r^2 - 2 M r +\chi^2 M^2 \,,
\end{align}
\end{subequations}
where $M$ is the mass of the SMBH and $\chi \equiv a/M$ is the dimensionless spin.

We denote the worldline of the secondary by $x^{\alpha}_{\bullet}$ and the four-velocity by
\begin{align}
    v^\alpha_{\bullet} = \frac{dx^\alpha_{\bullet}}{d\tau}
\end{align}
where $\tau$ is proper time. 
Stationarity and axisymmetry provides two conserved quantities for orbital motion, the specific energy and angular momentum
\begin{align}
    &\tilde{E}
    =
    -v_{\bullet t},
    \quad
    &\tilde{L}_z
    =
    v_{\bullet \phi}.
\end{align}
These conserved quantities can be combined with the normalization of the 4-velocity to obtain the following equations of motion~\cite{Drasco_2006} for the secondary
\begin{subequations}
\begin{align}
    &\left(\Sigma \frac{dr_{\bullet}}{d\tau}\right)^2
    =
    V_{r}
    \,,\\
    &\left(\Sigma \frac{d\phi_{\bullet}}{d\tau}\right)
    =
    V_{\phi}
    \,,\\
    &\left(\Sigma \frac{dt_{\bullet}}{d\tau}\right)
    =
    V_{t}
    \,,
\end{align}
\end{subequations}
where $\Sigma \equiv r^2 + a^2 \cos(\theta)^2$, and
\begin{subequations}
\begin{align}
    &V_{r} =  
    \left[\tilde{E} \left(a^2+r^2\right)
    -a \tilde{L}_z
    \right]{}^2
    -
    \left[(\tilde{L}_z-a
    	\tilde{E}){}^2
    +
    r^2\right]
    \Delta
    \,,\\
    &V_{\phi} =  
    \tilde{L}_z+
    a 	\tilde{E} \left(\frac{a^2+r^2}{\Delta }-1\right)
    -
    \frac{a^2 \tilde{L}_z}{\Delta }
    \,,\\
    &V_{t} = 
    a \tilde{L}_z \left(1-\frac{a^2+r^2}{\Delta }\right)+	\tilde{E}
    \left(\frac{\left(a^2+r^2\right)^2}{\Delta }
    -a^2
    \right)
    \,.
\end{align}
\end{subequations}
The potentials are evaluated on the worldline of the secondary when integrating the geodesic equations.
The expressions for the potentials for generic orbits can be obtained from Appendix A of~\cite{Drasco_2006}.

The orbital motion of the secondary can be parameterized using the quasi-Keplerian parameterization
\begin{align}
    r_{\bullet} = \frac{p M}{1 + e \cos (\chi_{\mathrm{orb}})}
\end{align}
where $p$ is the semi-latus rectum, $e$ is the orbital eccentricity and $\chi_{\mathrm{orb}}$ is the relativistic anomaly, which should not be confused with the dimensionless spin $\chi$.
Using the quasi-Keplerian parameterization, we can define the radial orbital frequency
\begin{align}
    \Omega_{r} = \int_{0}^{2\pi} \frac{dt}{d \chi_{\mathrm{orb}}} d\chi_{\mathrm{orb}} \,,
\end{align}
and the azimuthal frequency
\begin{align}
    \Omega_{\phi} = \frac{\Delta \phi}{2 \pi} \Omega_{r}\,,
\end{align}
where
\begin{align}
    \Delta \phi = \int_{0}^{2\pi} \frac{d\phi}{d \chi_{\mathrm{orb}}} d \chi_{\mathrm{orb}} \,.
\end{align}


\subsection{Relativistic gravitational potential of the small object}\label{sec:EMRI-potential}
In this paper, we restrict our attention to understanding the effect of the leading-order singular Newtonian-like potential of the object on density waves in an accretion disk.
Analytic expressions for the singular field near the worldline of an object are available from~\cite{Heffernan_2012,Pound_2014}. 
A review of the application of these techniques in the accretion-disk EMRI interactions case is available in Sec. IV of~\cite{HegadeKR:2025dur}.

Suppose that the small object is moving on a worldline $x^{\mu}_{\bullet}(t)$ in Kerr spacetime with four velocity $v^{\mu}_{\bullet}(t)$.
The singular Newtonian-like gravitational potential generated the small object at location $x^{\mu}$ to leading order is given by
\begin{align}\label{eq:sing-func-expr-1}
    h_{\mu\nu}(x)
    &\approx
    \frac{2 \, \mEMRI}{\textsf{s}_0} \left(g_{\mu \nu}(x_{\bullet}) + 2 v_{\bullet \mu} v_{\bullet \nu} \right)
\end{align}
where $\mEMRI$ is the mass of the secondary and $\textsf{s}_0$ is approximately the coordinate distance between the location $x$ and the worldline $x^{\mu}_{\bullet}$. 
There is considerable freedom in defining $\textsf{s}_0$ and one usually obtains very high order Taylor series expansions in infinitesimal coordinate distances from the worldline to obtain accurate expressions~\cite{Wardell_2012,Pound_2014,Bourg_2024}.

In this work, we use a simple approximation to $\textsf{s}_0$ for equatorial geodesics in Kerr spacetime. The worldline and four velocity of an equatorial circular geodesic in $(t,r,\phi,z)$ coordinates is
\begin{align}
    &w^{\mu}(t) = \left(t, r_{\bullet}(t),  \phi_{\bullet}(t), 0 \right)\,,\\
    &v^{\mu}(t) = \left(\frac{dt_{\bullet}}{d\tau},\frac{dr_{\bullet}}{d\tau}, \frac{d\phi_{\bullet}}{d\tau},0 \right) \,.
\end{align}
To approximate $\textsf{s}_0$, we first introduce Cartesian coordinates close to the equator
\begin{align}
    y^{\mu} = \left(t, r \cos(\phi), r \sin(\phi), z \right)
    \,,
\end{align}
and obtain the infinitesimal coordinate distance from the circular geodesic worldline in the equatorial plane 
\begin{align}
    &\Delta y^{\mu} \equiv \nonumber\\
    &\bigg(0, r \cos(\varphi) - r_{\bullet} \cos(\phi_{\bullet}), r \sin(\varphi) - r_{\bullet} \sin(\phi_{\bullet}),0 \bigg)\,.
\end{align}
Our approximation to $\textsf{s}_0$ is given by
\begin{align}
    \textsf{s}_0^2 \approx \left.\left[g_{\mu \nu} + v_{\mu} v_{\nu} \right] \frac{\partial x^{\mu}}{\partial y^{\alpha}} \frac{\partial x^{\nu}}{\partial y^{\beta}} \right|_{x_{\bullet}}
    \Delta y^{\alpha} \Delta y^{\beta}
    +
    \epssoft^2
    \,,
\end{align}
where $\epssoft$ is a Plummer softening length.
We use a simple prescription for the softening length
\begin{align}
    \epssoft = \aEMRI h_0 \bsoft\,,
\end{align}
where $\bsoft$ is a dimensionless number in the range $0.1-0.7$.
In general smaller values of $b$ strengthens the impact of the point mass potential; 
see Appendix C of Paper~\citetalias{Dittmann:2026rtj} for a discussion on the impact of $b$ on the torque for circular orbits.

In this paper, we analyze the perturbations in Fourier space. The expansion of $h_{\mu\nu}$ is
\begin{align}
    h_{\mu \nu}(t,r,\phi)
    =
    \sum_{m=-\infty}^{\infty}
    \sum_{\ell=-\infty}^{\infty}
    \hat{h}_{\mu \nu}^{m \ell}(r)
    e^{i m \phi - i \omega_{m\ell} t} \,,
\end{align}
where
\begin{align}
    \omega_{m\ell}
    =
    m\left(\Omega_\phi-\Omega_r\right)+\ell\Omega_r .
\end{align}
The Fourier coefficients are
\begin{align}
    \hat{h}_{\mu \nu}^{m\ell}(r)
    =
    \frac{1}{2\pi T_r}
    \int_0^{T_r} dt
    \int_0^{2\pi} d\phi\,
    h_{\mu\nu}(t,r,\phi)
    e^{-i m \phi + i \omega_{m\ell} t} .
    \label{eq:hmunu-fourier-coeff-time}
\end{align}
The Fourier coefficients obey several useful symmetry relations.
First, since $h_{\mu\nu}$ is real and
\begin{align}
    \omega_{-m,-\ell}
    =
    -\omega_{m\ell}
    \,,
\end{align}
we have
\begin{align}
    \hat{h}_{\mu\nu}^{-m,-\ell}
    =
    \left(
        \hat{h}_{\mu\nu}^{m\ell}
    \right)^{*}
    \,.
    \label{eq:hmunu-reality-symmetry}
\end{align}
Equivalently,
\begin{align}
    \hat{h}_{\mu\nu}^{-m,\ell}
    =
    \left(
        \hat{h}_{\mu\nu}^{m,-\ell}
    \right)^{*}
    \,.
    \label{eq:hmunu-reality-symmetry-2}
\end{align}

For equatorial bound orbits, we can obtain an additional symmetry by choosing the origin of time to correspond to periapsis and setting
$\phi_{\bullet}(0)=0$.
With this choice, the orbit is invariant under the discrete transformation
\begin{align}
    (t,\phi)
    \rightarrow
    (-t,-\phi)
    \,,
\end{align}
such that
\begin{align}
    r_{\bullet}(-t)
    &=
    r_{\bullet}(t)
    \,,
    \\
    \phi_{\bullet}(-t)
    &=
    -\phi_{\bullet}(t)
    \,.
\end{align}
The metric perturbation therefore satisfies
\begin{align}
    h_{\mu\nu}(-t,r,-\phi)
    =
    \sigma[\mu,\nu]
    h_{\mu\nu}(t,r,\phi)
    \,,
    \label{eq:hmunu-reflection-symmetry}
\end{align}
where, for the components relevant to equatorial motion,
\begin{align}
    \sigma[t,r]
    =
    \sigma[r, \phi]
    =
    -1
    \,,
\end{align}
and all other values of $\sigma[\mu,\nu]$ are equal to $1$.
Using Eq.~\eqref{eq:hmunu-reflection-symmetry} in the Fourier decomposition gives
\begin{align}
    \hat{h}_{\mu\nu}^{m\ell}
    =
    \sigma[\mu,\nu]
    \left(
        \hat{h}_{\mu\nu}^{m\ell}
    \right)^{*}
    \,.
    \label{eq:hmunu-fourier-reflection-symmetry}
\end{align}
Thus, the Fourier coefficients of the even components are real,
\begin{align}
    \hat{h}_{tt}^{m\ell},
    \quad
    \hat{h}_{t\phi}^{m\ell},
    \quad
    \hat{h}_{rr}^{m\ell},
    \quad
    \hat{h}_{\phi\phi}^{m\ell},
    \quad
    \hat{h}_{zz}^{m \ell}
    \in
    \mathbb{R}
    \,,
\end{align}
while those of the odd components are purely imaginary,
\begin{align}
    \hat{h}_{tr}^{m\ell},
    \quad
    \hat{h}_{r\phi}^{m\ell}
    \in
    i\mathbb{R}
    \,.
\end{align}
Combining Eqs.~\eqref{eq:hmunu-reality-symmetry-2}
and~\eqref{eq:hmunu-fourier-reflection-symmetry}, we obtain
\begin{align}
    \hat{h}_{\mu\nu}^{-m,\ell}
    =
    \sigma[\mu,\nu]
    \hat{h}_{\mu\nu}^{m,-\ell}
    \,.
    \label{eq:hmunu-ml-symmetry}
\end{align}
Therefore, it is sufficient to calculate modes with $m>0$ while retaining both positive and negative values of $\ell$.
The modes with $m<0$ can then be reconstructed using
Eq.~\eqref{eq:hmunu-ml-symmetry}.
\subsection{Diagnostics}\label{sec:torque-power-diag}
The advected angular momentum flux $F_J$, radially integrated torque $\mathfrak{T}$, advected energy flux $F_E$ and the power $\mathfrak{P}$ can be obtain using
\begin{subequations}
\begin{align}
    &F_J = \left< \sqrt{-g} j^{r}_{J} \right>
    \,,\\
    &\mathfrak{T} = 
    \frac{1}{2}\int_{r=a_{\bullet}}^{r} dr'  \sqrt{-g} \left< \delta_{\xi} T^{\alpha \beta} \partial_{\phi} h_{\alpha \beta} \right>
    \,,\\
    &F_E = \left< \sqrt{-g} j^{r}_{E} \right>
    \,,\\
    &\mathfrak{P}
    =
    -\frac{1}{2}\int_{r=a_{\bullet}}^{r} dr'  \sqrt{-g} \left< \delta_{\xi} T^{\alpha \beta} \partial_{t} h_{\alpha \beta} \right>
    \,.
\end{align}
\end{subequations}
where $\delta_{\xi} T^{\alpha \beta}$ is defined in Eq. (40) of Paper~\citetalias{Dittmann:2026rtj}, and, 
\begin{subequations}
\begin{align}
    &j^{r}_{J} \equiv \delta p \delta u^{r} u_{\phi} + \left(\varepsilon + p \right) \delta u^{r} \delta u_{\phi}
    \,,\\
    &j^{r}_{E} \equiv 
    -\delta p \delta u^{r} u_{t} - \left(\varepsilon + p \right) \delta u^{r} \delta u_{t}
    \,.
\end{align}
\end{subequations}
The operator $\left<\cdot\right>$ denotes the integral over $\phi$. To compute the average, one can use standard Fourier identities to show that for real $X$, $Y$
\begin{align}
    &\left< X Y \right> 
    \equiv \int_{0}^{2\pi} X Y d\phi \,,
    \nonumber\\
    &= 
    2 \pi \sum_{m=-\infty}^{\infty} \sum_{\ell = - \infty}^{\infty}  \sum_{\ell' = -\infty}^{\infty}
    \hat{X}_{m \ell} \hat{Y}^{*}_{m \ell'} e^{- i \Omega_r (\ell - \ell') t }
    \,,
    \nonumber\\
    &=
    2\pi\,
    \sum_{\ell=-\infty}^{\infty}
    \sum_{\ell'=-\infty}^{\infty}
    \mathrm{Re}
    \left[
    \hat{X}_{0\ell}
    \hat{Y}_{0\ell'}^{*}
    e^{-i\Omega_r(\ell-\ell')t}
    \right]
    \nonumber\\
    &
    +
    4\pi\,
    \sum_{m=1}^{\infty}
    \sum_{\ell=-\infty}^{\infty}
    \sum_{\ell'=-\infty}^{\infty}
    \mathrm{Re}
    \left[
    \hat{X}_{m\ell}
    \hat{Y}_{m\ell'}^{*}
    e^{-i\Omega_r(\ell-\ell')t}
    \right]
    \,.
\end{align}
We also define a time average
\begin{align}
    &\llangle X Y \rrangle
    \equiv 
    \frac{\Omega_r}{2\pi}
    \int_{0}^{2\pi/\Omega_r}
    \int_{0}^{2\pi}
    X Y
    dt d\phi
    =
    2\pi\,
    \sum_{\ell=-\infty}^{\infty}
    \mathrm{Re}\left[
    \hat{X}_{0\ell}
    \hat{Y}_{0\ell}^{*}
    \right]
    \nonumber\\
    &
    \quad
    +
    4\pi\,
    \sum_{m=1}^{\infty}
    \sum_{\ell=-\infty}^{\infty}
    \mathrm{Re}
    \left[
    \hat{X}_{m\ell}
    \hat{Y}_{m\ell}^{*}
    \right]
    \,.
\end{align}

The total torque and the power delivered by the secondary can be computed as time averages
\begin{subequations}
\begin{align}
    &T  = \left<\mathfrak{T}\right>(r_{\mathrm{out}}) - \left<\mathfrak{T}\right>(r_{\mathrm{in}}) \,,\\
    &P = \left<\mathfrak{P}\right>(r_{\mathrm{out}}) - \left<\mathfrak{P}\right>(r_{\mathrm{in}})
    \,.
\end{align}
\end{subequations}
The torque and power on the EMRI orbit are simply negative of these quantities
\begin{align}
    \dot{E} = -P \,, \quad 
    \dot{L} = - T \,.
\end{align}
\section{Numerical Methods}
\subsection{Discretization}\label{app:discretize}
The linearized, forced fluid equations take the schematic form Paper~\citetalias{Dittmann:2026rtj}
\begin{equation}
\frac{d}{dr}\mathbf{y} = \mathbf{C}\cdot \mathbf{y} + \mathbf{S}.
\end{equation}
After discretizing our grid, as described in Appendix \ref{app:grid}, we can solve for the values of the fluid variables ($\mathbf{y}$) given $\frac{d}{dr}\mathbf{y}$ and boundary conditions (Appendix \ref{app:bcs}). Let us consider integrating the governing equation over the interval $[r_i,r_{i+1}]$, of width $\Delta r$.  Paper~\citetalias{Dittmann:2026rtj} employed a second-order trapezoidal scheme to integrate the governing equations, but to accelerate our calculations here we use a 4th-order method. We first write down an expression for the approximate, 4th-order accurate, value of the fluid variables at the midpoint of the integration domain using Hermite interpolation,
\begin{align}
&\mathbf{y}\left(\frac{1}{2}(r_i + r_{i+1})\right)  \approx \tilde{\mathbf{y}}(r_{i+\frac{1}{2}}) \equiv \nonumber \\ & \frac{1}{2}\left(\mathbf{y}(r_i) + \mathbf{y}(r_{i+1})\right)+\frac{\Delta r}{8}\frac{d}{dr}\left(\mathbf{y}(r_i) - \mathbf{y}(r_{i+1})\right),
\end{align}
which we then use alongside Simpson's rule, 
\begin{equation}
\mathbf{y}(r_{i+1})\!-\!\mathbf{y}(r_i)\!\approx\! \frac{\Delta r}{6}\frac{d}{dr}\left(\mathbf{y}(r_{i}) + 4\tilde{\mathbf{y}}(r_{i+\frac{1}{2}}) + \mathbf{y}(r_{i+1})\right)
\end{equation}
to arrive at a sparse linear system we can use to approximate $\mathbf{y}(r)$ at 4th-order accuracy. This higher-order method makes it feasible to accurately compute the large number of eccentric modes relevant to eccentric EMRIs. 

\subsection{Boundary conditions}\label{app:bcs}
At each radial boundary $r_b$, we compute the eigenvalues $k$ and eigenvectors $\boldsymbol{Y}$ of the local coefficient matrix, as in Eq.~(66) of Paper~\citetalias{Dittmann:2026rtj},
\begin{align}
    \boldsymbol{C}(r_b)\cdot\boldsymbol{Y} = k\boldsymbol{Y}\,.
\end{align}
When $\mathrm{Im}[k]\neq 0$, we select the outgoing branch, and this selection is based on the radial group velocity 
\begin{align}
    v_g = \frac{\mathrm{Im}[k]}{\left(m \left(\Omega_{\phi} - \Omega_r \right) + \ell \Omega_r - m \Omega \right)}
\end{align}
which is negative at the inner boundary and positive at the outer boundary. 
When the eigenvalues are real, the solutions are evanescent. 
We choose the largest $k$ at the inner boundary and the smallest $k$ at the outer boundary, so that the local solution
$\exp[k(r-r_b)]$ decays faster or grows more slowly away from the domain.
At each boundary we then set
\begin{align}
    \boldsymbol{y}(r_b) = c_1\boldsymbol{Y}\,,
\end{align}
where $c_1$ is a complex amplitude determined by the forced solution.
Numerically, it is easier to impose a Neumann condition, see Eq. (68) of Paper~\citetalias{Dittmann:2026rtj}.
\subsection{Grid generation}\label{app:grid}
The grid on which we solve the linearized forced fluid equations in this work, using the collocation scheme described in Section \ref{app:discretize}, is qualitatively similar to the grid used in Paper~\citetalias{Dittmann:2026rtj}, but modified to handle cases where either the ILR or OLR does not exist or does not fall within the computational domain. 
We begin by determining the extent of the grid. First, we determine whether the inner and outer Lindblad resonances exist for a given mode, and their locations $r_{\rm ILR}$ and $r_{\rm OLR}$. 
We set a trial inner boundary to just inside the innermost stable circular orbit for a given spin $r_{\rm in}'=0.99 r_{\rm ISCO}$, and a trial outer boundary to $r'_{\rm out}=\max{(10a_\bullet, 4r_{\rm OLR} )}$, and then calculate the WKB wavenumber for the mode $k_{\rm WKB}(r)$ over a log-spaced grid spanning $[r'_{\rm in},r'_{\rm out}]$. We then somewhat heuristically determine the regions over which the WKB approximation is valid by checking whether it satisfies the inequality $k(r)r>10/h_0$. 
For each Lindblad resonance that exists for a given mode, we integrate outward from that resonance and integrate $\int k(r)dr$ from the point nearest to corotation where the mode is reasonably described by the WKB approximation ($r_{\rm WKB}$) until we determine the radius at which the integral reaches a value of 30 and about $15/\pi$ local wavelengths have been included in the domain beyond $r_{\rm WKB}$, and set this as the new inner or outer boundary for the subsequent calculation. 
If one of the Lindblad resonances is missing, we instead use the initial trial value of $r'_{\rm in}$ or $r'_{\rm out}$. We also ensure that the innermost boundary of the grid, $r_{\rm in}$, is less than or equal to $a_\bullet - 2h_0a_\bullet$ and similarly that the outer boundary satisfies $r_{\rm out}\geq a_\bullet + 2h_0a_\bullet$. 

Once the boundaries of the grid have been chosen, we begin by constructing a trial grid near the corotation resonance, located at $r_c$, 
\begin{align}
    r_{C,\mathrm{grid}} = r_c + \sigma_{w,c} \frac{\sinh(s_c x)}{\sinh(s_c)}
\end{align}
where $x$ is uniformly spaced in $[-1,1]$ with $n_C$ points. By default we set $n_C=1000$, $\sigma_{w,c}=10^{-3}r_c$, and $s_c=6$. We then use finite differences to find the corresponding grid spacing in the corotation region, $\Delta r_C$. Outside the region of the corotation grid, we define a background grid spacing such that $\Delta r_b=r/(2n_C)$. We smoothly connect the corotation and background grid spacing functions into a ``base'' resolution scheme, $\Delta r_B(r)$, using the C1 smooth interpolation scheme introduced in \cite{10.1145/321607.321609}. We also define a WKB wavenumber-based grid spacing scheme, such that $\Delta r_{\rm WKB} = 1/(n_W \max{(k(r), 10^{-8})})$, where we typically set $n_W=8$. Using $\Delta r_B(r)$ and $\Delta r_{\rm WKB}(r)$ as guides, we then attempt to determine a grid spacing to use from the edge of $r_C$ to the inner and outer boundaries.

Similarly to Paper~\citetalias{Dittmann:2026rtj}, we define a smooth minimum function 
\begin{align}
    \rm{smoothMin}(a,b) &= \dfrac{a\exp(a/f) + b\exp(b/f)}{\exp(a/f)+\exp(b/f)}\,,\\
    f&=-\max(a,b)/32\,.
\end{align}
We introduce a free scaling parameter in each region, inner and outer, and take trial grid spacings according to $\Delta r'=\left[n_W/(n_W+\delta)\right] \rm{smoothMin}(\Delta r_{\rm WKB},\Delta r_B)$, where we numerically optimize the value of $\delta\in[0,1]$ such that the inner and outer grids extend to floating-point accuracy from the boundary of $r_C$ to the boundaries of the domain. We then join the inner, central, and outer sections to construct the final grid. The resolution is controlled by scaling $n_W$ and $n_C$, the target numbers of points per wave and points per corotation region. 

\begin{figure}
    \centering
    \includegraphics[width=0.98\linewidth]{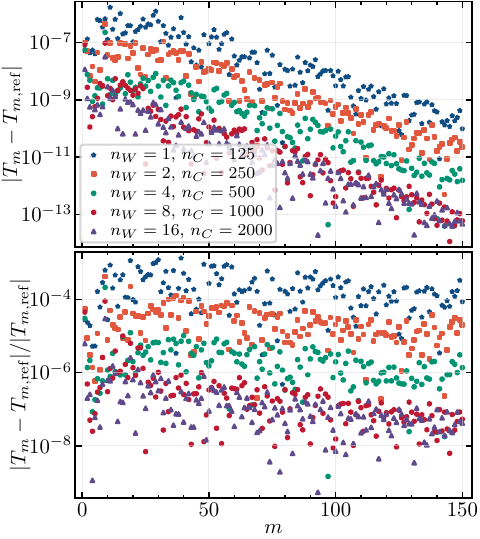}
    \caption{Per-mode torque convergence vs grid resolution for $e=0.7$, $\mathfrak{p}=\mathfrak{q}=\chi=0$, $a_\bullet/M=30$. The reference calculation here used $n_W=32$ and $n_C=4000$.}
    \label{fig:grid_convergence}
\end{figure}

\subsection{Convergence}
Below, we briefly test the convergence of our numerical scheme. 
There are two main sources of numerical error remaining in our discretization scheme: the finite number of harmonics for the forcing of the EMRI on the disk, and the finite numerical resolution of the grid on which we apply our collocation scheme. In Fig.~\ref{fig:grid_convergence}, we illustrate the torque per mode, in absolute and relative terms, compared to a reference solution. 
The relative per-mode errors in our calculations are about $10^{-4}\%$, and the limiting factor appears to be the condition number of the matrix our scheme is required to invert for each mode. 

\begin{figure}
    \centering
    \includegraphics[width=0.98\linewidth]{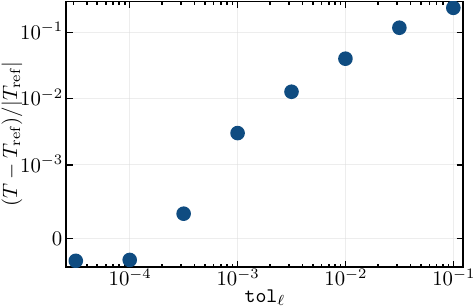}
    \caption{Convergence of the total torque as a function of the adaptive tolerance parameter for the $\ell$-modes. The parameters used for this convergence study are $e=0.7$, $\mathfrak{p}=\mathfrak{q}=\chi=0$, and $a_\bullet=30 M$. For very low tolerances, the additional torques from each mode are so small that they are dominated by numerical noise, and the torque errors oscillate about zero.  The reference calculation here sets $\texttt{tol}_\ell=10^{-5}$.}
    \label{fig:tol_convergence}
\end{figure}

We also truncate the number of $(\ell,m)$ modes we keep in each torque calculation. For the parameters studied here, we use $m_{\mathrm{max}} = 150$. 
Given an $m$-mode, we adaptively pick the number of $\ell$ modes using the fact that the number of $\ell \neq m$ modes needs to scale with eccentricity.
We first calculate all the modes $\ell = m$ for $1 \leq m \leq m_{\mathrm{max}}$; for a circular orbit, the calculation would stop here.
For eccentric orbits, we successively compute non-diagonal shells with width $|\ell - m| = k$ for $k>0$.
After each $k$-th shell is finished, we check if the marginal gain in total torque is less than a small number $\texttt{tol}_{\ell}$.
\begin{align}\label{eq:tol-condition}
    \left|\frac{\sum_{m=1}^{\mathrm{m_{\mathrm{max}}}}\sum_{|\ell - m| = k} T_{\ell m}}{\sum_{m=1}^{\mathrm{m_{\mathrm{max}}}}\sum_{|\ell - m| \leq k} T_{\ell m}} \right|
    \,
    \&
    \,
    \frac{\sum_{m=1}^{\mathrm{m_{\mathrm{max}}}}\sum_{|\ell - m| = k} \left|T_{\ell m} \right|}{\sum_{m=1}^{\mathrm{m_{\mathrm{max}}}}\sum_{|\ell - m| \leq k} \left|T_{\ell m}\right|} 
    <
    \texttt{tol}_{\ell}
    \,.
\end{align}
Suppose that this criteria is satisfied at $k=k_{0}$;
to avoid spurious cancellations, we continue the calculation for the next 10 successive shells, $k \in \left[k_{\mathrm{0}}+1, k_{\mathrm{0}}+10\right]$ and only stop the calculation when all of these shells also satisfy Eq.~\eqref{eq:tol-condition}.
As we see from Fig.~\ref{fig:tol_convergence}, the results converge as we vary $\mathrm{tol}_{\ell}$ for $e=0.7$. The calculations in the manuscript use $\mathrm{tol}_{\ell} = 3 \times 10^{-4}$.

\end{document}